# Microwave Inactivation of Respiratory Viruses: Proposals and Intrinsic Limitations

Gaspare Galati, Gabriele Pavan

*Department of Electronic Engineerig, Tor Vergata University of Rome*
*and CNIT (Italian Interuniversity Consortium for Telecommunications), Research Unit of Rome*
Via del Politecnico, 1 – 00133 Rome, Italy

gaspare.galati@uniroma2.it
ORCID: 0000-0003-1805-4640

gabriele.pavan@uniroma2.it
ORCID: 0000-0002-5318-7265

***Abstract*—The use of non-thermal, human-safe electromagnetic (e.m.) waves in the GHz range to inactivate viruses has been proposed by a few groups. It is allegedly based on a transformation of a microwave photon into a phonon. It is claimed that such a 1:1 transformation produces a so-called Structure Resonance Energy Transfer (SRET) strong enough to break the capsid due to Confined Acoustic Vibration (CAV) at virus-specific frequencies. However, to the best of our knowledge, e.m. photons’ absorption in bulk or in organic media generates many thermal phonons across a wide frequency spectrum according to the widely known microwave heating effect. Air sanitization by human-safe irradiation inactivating respiratory viruses is of course an interesting aim. Hence, this paper poses the question: can human-safe (non-thermal) microwave irradiation inactivate viruses?**

## 1. Introduction and Aim

The contagion due to droplets and/or aerosol emitted by the normal human activities of breathing and speaking, as well as by coughing and sneezing, has been widely studied in the past [1–13], with a peak of interest during the COVID-19 period.

The standard strategies of virus disinfection use high temperatures, chemical agents and ultraviolet (UV) irradiation, with the latter generally in the UV-C1 band $\lambda$ = 254 nm) [14–19].

In recent years, a different approach proposed by a few groups uses microwaves. The pertaining leading papers are by a group of researchers from Taiwan University [20–22] and in some ensuing papers. In this paper we comment on the alleged inactivation of respiratory viruses by human-safe, non-thermal microwave irradiation.

Section 2 addresses the biophysical context. Section 3 analyzes and criticizes, whenever needed, the pertaining publications. Section 4 includes a quantitative examination of the literature on virus inactivation by microwave radiation. Section 5 presents and analyzes a proposal for electromagnetic modeling and for the evaluation of the needed field intensity level. Comments and conclusions are presented in Section 6. More technical analyses are exposed in [23].

## 2. The Threat of Respiratory Viruses

Humans produce respiratory droplets ranging, in the diameter $D$, from about 0.1 µm to 1 mm [3]. Smaller aerosols (≤ 5 µm) are buoyant in air up to some minutes (depending on the velocity of the airflow which can move them over metric distances).

Conventionally, the 5 µm diameter is the upper limit for particles that can remain suspended in still air for more than 5 seconds when emitted from a height of 1.5 m. These smaller particles quickly reach 1 or 2 meters from the emitter and can be inhaled.

Aerosols and droplets may contain infectious viruses. The typical average diameter of a respiratory virion (Influenza A and SARS COV-2) is 100 nm [24, 25]) with a pseudo-spherical shape.

Estimates based on average SARS-COV-2 viral loads *in sputum* indicate that one minute of loud conversation could generate over 1000 aerosols containing virions. Assuming the high viral titers for infected super-emitters (with a viral load 100 times higher than the average), this results in over 100,000 virions in droplets emitted per minute of conversation [3].

The size diameter distribution of respiratory aerosols, as reported in [6], is multimodal, with peaks around 0.1 µm, 0.2−0.8 µm, 1.5−1.8 µm, and 3.5−5.0 µm, each one from a different generation site, production process, and expiratory activity. The smaller the size, the deeper the aerosols originate in the respiratory tract. Most exhaled aerosols are < 5 µm, with a large fraction < 1 µm, for most respiratory activities. Normal breathing has been shown to release up to 7200 aerosol particles per liter of exhaled air [6].

In samples collected from influenza patients while breathing, talking, and/or coughing, more than half of the viral RNA was found in aerosols < 4 µm to 5 µm [6,7]; it is shown that in quiescent ambient air, respiratory particles of 5 µm take approximately 30 min to fall to the ground from a height of 1.5 m; a 10 µm respiratory particle takes 10 min to fall from a height of 2 m and a 1 µm particle takes 16 h to fall the same height. This timescale leaves ample time for transport and inhalation exposure at long distance. The related infection problems are discussed in [8–13]. In [26], the stability of SARS COV-2 and SARS COV-1 in aerosols and on various surfaces is evaluated and the decay rates are estimated.

In [10], it is shown that droplets/aerosol in long-range airborne transmission generally support a one-virion assumption for most viral load ranges. However, for short range airborne transmission, the impact of multi-virion aerosols on infection risk must be considered.

To define a sanitization process for viruses, the European Regulation (EN 14476) fixed an inactivation threshold in viral titer of at least 4−log. This means that on $10^4$ initial viral particles, a maximum of one particle survives, i.e., the inactivation rate is 99.99 %.

# 3. On the Inactivation of Viruses by Electromagnetic Irradiation

## *A. Thermal/Non-Thermal Effects for Viruses Inactivation*

In principle, electromagnetic waves can produce thermal or (by means of an alleged physical resonance) non-thermal effects on viruses. Thermal effects increase the surrounding temperature, inducing drastic changes in the virus morphologies that can inactivate them. In [27], the potential use of electromagnetic radiation is analyzed for thermal inactivation of pathogens within aerosolized droplets on a micrometer-length scale. For saline solutions the inactivation is significantly enhanced in the range 10 − 100 GHz.

The preliminary study in [28], with coronaviruses in suspension, analyzes the possibility of using heating to destroy SARS COV-2 related viruses, like the operation of a microwave oven. A thermal disinfection at 60 °C, for 30 min, 65°C for 15 min and 80 °C for 1 min is effective in strongly reducing SARS COV-2 (coronavirus) infectivity by at least 4−log. The nucleo-capsid protein of SARS COV-2 is completely denatured in 10 min at 55 °C.

The deactivation of viruses based on non-thermal effects is analyzed and reviewed in [29], with recommendations about future research directions.

## *B. Literature on the inactivation of viruses: 2009 – 2015*

To describe the mechanism of absorption of far infrared radiation by solid nanoparticles of titanium dioxide ($TiO_2$), the authors of [30] considered a model in which the nanoparticle has an outer shell of negative charge, with total charge equal to $q$, while its interior is positively charged, so that the nanoparticle is neutral overall. Hence, to describe the power absorption of a nanoparticle due to the interaction with an external e.m. field, they used a simple *damped mass-spring model*, [23]. Such a case (a crystalline solid matter in a highly ordered, periodical three-dimensional lattice structure), *photon-to-phonon* conversion is possible. On the other hand, in irregular organic or bulk structures this conversion is limited to the random generation, by each e.m. photon, of many thermal phonons.

In [31], modeling viruses as spherical particles in a medium, low-frequency vibrational modes were calculated using the elastic continuum theory. Ref. [32] describes a resonance-enhanced dipolar interaction between terahertz photons and confined acoustic phonons in nanocrystals. From the measured transmission spectra, the photon frequency of the resonant absorption is inversely proportional to the diameter $D$ of the nanocrystals and agrees with that of alleged dipolar active *confined acoustic vibration* (CAV) modes. Considering the elastic properties of viruses [33], the alleged resonance frequency as $f = V_L/2D$, is derived, where $V_L$ is the longitudinal sound velocity and $D$ is the diameter of the particle.

This concept was taken up again and applied to viruses. For Influenza A ($D \sim 100$ nm and $V_L = 2400$ m/s), the derived resonance frequency is about 12 GHz [34], [35].

The proposal of a microwave resonant absorption involving CAVs is first (2009) found in [20], where microwave absorption peaks in virions are attributed to dipolar coupling, causing CAVs of viruses to modify the dipole moments and resulting in some microwave resonant absorption. For Enterovirus 71 ($D \sim 30$ nm), a resonant absorption is alleged at 45 GHz; for Influenza A virus, it is around 12 GHz, with a higher order mode at 26 GHz.

In [21] it is shown that the hydration levels on the capsid surface of viruses could affect the bandwidth induced by CAVs. A viscous medium may strongly dampen the vibrations and decrease the resonance quality factor of the modes.

The analysis proposed in [22] (by National Taiwan University, as well as [32]) is based upon the undemonstrated hypothesis that a spherical virus is *“like a homogeneous sphere but with opposite and equal charges in the core and shell regions”* (page 3 of [22]). Another claim is shown in the introduction of [22]: *“Theoretically this SRET process is an efficient way to excite the vibrational mode of the whole virus structure due to a 100 % energy conversion of a photon into a phonon of the same frequency”*. Following this approach, the damped mass-spring model was used to estimate the microwave power threshold for virus inactivation.

In [22], a low inactivation level (38 %) of H3N2 viruses was observed when illuminating the viral solution by 8 GHz microwaves at 82 $W/m^2$. A 100 % inactivation level was obtained at a power density roughly 6.7 times higher than the IEEE Microwave Safety Standard value for people in open public spaces [36] (at 8.2 GHz, this limit corresponds to as much as 122 $W/m^2$ i.e. to 214 V/m). The hypothesis of SRET/CAV inactivation was recently corrected by Adair [37] where we read: *“... the limitations on energy transfers that follow from the limited coupling of these resonances to the electromagnetic field have not generally been considered. We show that this coupling must generally be very small and thus the absorbed energy is so strongly limited that such resonances cannot affect biology significantly even if the systems are much less strongly damped than expected from basic dissipation models”*. In [38] it is shown that the evidence of this strong limitation has been accepted by the corresponding Author of [20-22, 32].

About the microwave power limits, note that most National regulations establish much lower limits than the IEEE; in Germany and France the limit is 4.5 $W/m^2$ (41.2 V/m), in Poland, Switzerland and Italy the limit is 0.095 $W/m^2$ (6 V/m), a value recently extended (Italian Law no. 214/2023 for compatibility with the 5G system) to 15 V/m, i.e., about 0.6 $W/m^2$. Therefore, the value of 122 $W/m^2$ is about 200 times higher than the Italian regulations.

## *C. Literature on the inactivation of viruses: 2015–2025*

At the inception of COVID-19 (early 2020), in USA, the Air Force Research Laboratory (AFRL) scientists started to investigate the potential usage of electromagnetic radiation to sterilize areas contaminated with the SARS COV-2 virus, with the main aim to protect the military medical personnel.

The AFRL project, named *“Viral Inactivation by Directed Energy Radiation (VIDER)”* began on March $20^{th}$, 2020.

Starting from the fact that the Spike (S) protein on the surface of the viral membrane (*Figure 1*) is responsible for the viral entry into host cells, the discovery of methods to inactivate the entry of SARS COV-2 through disruption of the S protein binding to its cognate receptor on the host cell has been analyzed in [39] and [40] from the research group at the Air Force Research Laboratory in USA.

By a Molecular Dynamics (MD) simulator, [40] explores the effects of electric field orientations on spike proteins of SARS COV-2 virions.

In [41], the dynamic motion of SARS COV-2 spike protein has been simulated, and a resonance frequency has been identified at 7.3-7.4 GHz to the intrinsic vibration of the spike protein (which is fully different from the previously proposed viral shell-core dipole SRET model).

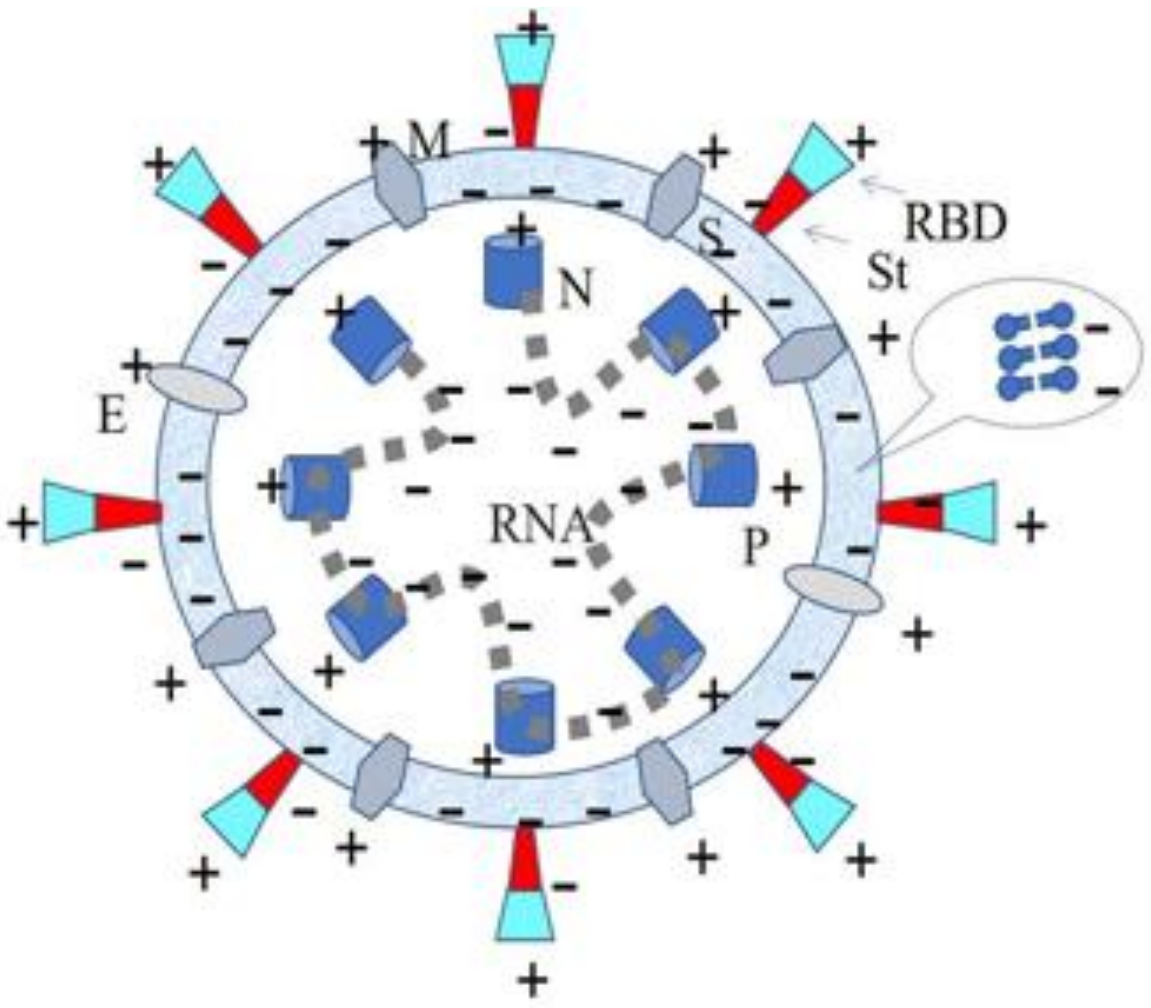

*Figure 1. Spherical approximation of a SARS COV-2 virus (secondary and tertiary structures are neglected) with the charge distribution (from* [57]*, Creative Commons Attribution 4.0 International, CCBY 4.0license).*

In the remaining literature, the recommendations proposed in [29] do not appear to be respected; different experimental and simulation studies on measuring the natural vibrational frequencies for SARS COV-2 have estimated different values.

Even worst, some recent articles show a strong emphasis and hype on the use of microwaves to deactivate viruses. This is the case of [42], that deserves some comments.

First, its Authors declared that, after an automated search providing 305 papers, only 16 were considered. Note that a review of 22 publications before 2022 is available in [43].

Second, [42] has an advertising style and contains as much as ***thirteen*** nearly equal sentences (i.e., *the microwave technology ... within the GHz range ... adhering to strict regulatory standards ... has emerged as a ... method for mitigating the airborne transmission of ... respiratory viruses including SARS COV-2…*) declaring an alleged inactivation of respiratory viruses by microwave, as follows: *“Microwave resonant absorption (MRA) ... arises when MW frequencies align with the Confined acoustic vibration (CAV) modes of spherical or rod-shaped virions ... this technology operates at MW power density significantly below ... 100 $W/m^2$”.*

Nothing is written in [42] about its (uncommented) Reference N. 11, i.e., the paper [44] by Cantu et al., which mentions a 77 % inactivation effectiveness only.

On the other hand, in Table 1 of [45] the Influenza A virus H3N2 in solution was irradiated in a frequency range of 6-12 GHz: a 100 % inactivation ratio was achieved at an alleged resonance frequency of 8.4 GHz with a power density as large as 810 $W/m^2$.

In Section III of [46] we read: *“Test were performed by UNIMI (University of Milan) staff”*. However, this paper is only signed by personnel from the Elettronica Group.

About the experiment we read: *“The viruses were exposed to the following conditions: frequency from 8 to 11 GHz, electromagnetic field amplitude close to 6 V/m for a duration of 600 s”*. The results (Tables I and II in Section III C) show an inactivation of 87 % for SARS COV-2 and > 90 % for H1N1 viruses. Aerosol particles were generated with size of 1 μm. These data are commented on together with the content of the ensuing paper [47]. The following claim in [47] is not confirmed by any result: *“Through an experimental in vitro model, the resonant energy transfer effect from microwaves to the virus was demonstrated, effectively inactivating the Wuhan variant of SARS COV-2 in aerosols. Importantly, the microwave power density used in this technique remains well within the safety limits set by worldwide regulatory agencies”.* In the experiment described in [47], particles with a size up to 10 μm were generated with a commercial (Omron) aerosol generator. Commercial generators optimize the particle’s size for their absorption in the human respiratory system, and their size distribution is mostly concentrated on the 5-10 micrometers interval, [48], which differs from the interval of aerosols generated by breathing (and speaking), [49] and [50]. This discrepancy invalidates the results of [46] and [47].

Another important aspect is in the power level. In both papers [46], [47] the documentation neglects the radiated power level, limiting to write *“about 6 V/m”*, with no data on the antenna pattern nor on the input power. The e.m. field in the aerosol chamber is expected not to be uniform. This important feature is shown in the color-graph of Figure 1 of [51], another paper by this group, where the average value in the chamber is of the order of 120 to 140 V/m with a peak value of 200 V/m and a minimum of 40 V/m. This means that the power levels in [51] are about 400 or 500 times those in [46] and [47], creating a big discrepancy.

There are two aspects of the results in [51] which do not appear compatible with the alleged SRET/CAV.

(i) The wide-band frequency response, (see Table 1 of [51] showing the percentage reduction in H5N1 viral titers across different microwave frequency bands). The related results contrast with resonance, which is intrinsically a narrow-band phenomenon.

(ii) The strong dependence on the exposure time of the percentage of inactivation, measured by the H5N1 viral titer reduction, see Table 2 of [51], which contrasts with SRET/CAV being an alleged nearly instantaneous phenomenon.

A minor discrepancy is found in the final declaration of Competing interests in [51] where we read *“The remaining authors declare that they have no conflicts of interest related to this work”*; they are S. Brusaferro, G. P. Privitera and A. Sangiovanni-Vincentelli, while in the Conflicts of Interest Statement in [47] we read *“A. Sangiovanni-Vincentelli receives consulting fees from Elettronica S.p.A., sponsoring the study”*. Moreover, prof. Brusaferro and prof. Privitera are the Advisory Board of e4life (https://www.e4.life/it/advisory-board/ ) and prof. Sangiovanni Vincentelli is the Chair of the Board of the society e4life (https://www.e4.life/en/), a joint venture formed by ELT Group (Elettronica) and Lendlease with the goal of developing and commercializing devices based on innovative e4shield™ technology to combat airborne respiratory viruses.

Voices out of the SRET/CAV chorus are in [44], [52], [53] and [54]. In [44], we read: *“From this study, we cannot prove that SRET is occurring .... However, we did find that the overall effect appeared to be much less defined than in previous publications. This would suggest that another mechanism can account for the loss of viral infectivity during RF exposure.”* and *“Therefore, at this time we cannot recommend the use of RF technologies to neutralize coronavirus under the conditions tested within the present study”.* Finally, the Ph.D. thesis in [19] analyzes four mechanisms to inactivate the SARS COV-2 coronavirus: High temperature, Ultraviolet-C radiation, Chemical disinfection, and finally *"Inactivation of pathogens using electric fields on a microchip platform"*. The latter method considers DC or kHz fields, not microwave: no mention of SRET is present in this Ph.D. thesis.

## 4. Quantitative Examination of the Literature on the Inactivation of Viruses Using Microwaves

Using Scopus, we implemented a paper search (time span: 2008–2025), based on the words: *viruses inactivation, microwaves resonant absorption, Confined Acoustic Vibrations, Structure Resonance Energy Transfer* (with the acronyms CAV and SRET) in the title or in the abstract or in the keywords.

After manual refinement, eliminating a low-quality paper published in a predatory journal and adding other relevant documents found in the References of the previous papers or known by previous research, 49 documents were selected. The publications are distributed as follows: Journal 81.6%, Conference Proceeding 14.3% and, finally, one Report and one Patent 4.1%. The time distribution, shown in [23], has a peak around the year 2023, obviously related to the COVID-19 pandemic.

In 2026, two papers [55, 56] have been published. In [55], the alleged inactivation ability of SRET/CAV is proposed once again, by the ELT (Elettronica SpA) group, as an effective sanitization technology against airborne viruses, including the human respiratory syncytial virus. Tests are executed at 21 °C, while the infecting aerosols/droplets are, of course, emitted at about 36 °C. In Fig. 4 of [55], a color-bar shows e.m. field intensity values between 500 V/m and 40 V/m, much higher than the *"human-safe"* ones.

In [56], investigations led by the Air Force Research Laboratory (USA) are presented involving the interaction between 4.0 GHz microwave radiation and bovine coronavirus (BCoV), with the aim to better analyze the roles of thermal and non-thermal effects in radio frequency (RF)-induced viral inactivation. Despite viruses being exposed to high-RF electric field amplitudes (41.5 ± 5.2 kV/m), analysis via TCID50 assays revealed no statistically significant reduction in virus survival as compared to controls, hence, lighting the need for further studies.

## 5. On the Proposals for Electromagnetic Modeling of Virions in View of Their Inactivation

### *A. Modeling the Electromagnetic Interaction*

In [22], virions are modelled as spherical homogeneous nanoparticles whose resonance absorption frequencies are predicted by the elastic continuum theory. Of course, this is an oversimplified model. In [57], a much more realistic (and complicated) model for the charge distribution of a SARS COV-2 virion is described as shown in Figure 1.

In this model, the charge distribution is uneven and is related to the main components of the virus, i.e., RNA, nucleocapsid proteins (N), membrane phospholipids (P), membrane proteins (E and M), and surface spike proteins (S), with the characteristic receptor-binding domain (RBD) and stalk (St), mostly covering the main functional subunits of the spike protein, S1 and S2.

Using such a model, the total charge of the SARS COV-2 virus is estimated to be equal to 4650 $e^-$ [57], and many resonant frequencies result.

### *B. Overall Evaluation of the Electric Field $E_0$ able to Inactivate Viruses by an Alleged Electromagnetic-to-Acoustic Resonance Energy Transfer*

With the simplified model of a virus as a damped mass-spring system, an attempt to estimate the threshold of the electric field $E_0$ able to inactivate viruses is described in [22], where the charge $q$ was estimated by equaling, at the resonance frequency $\omega_0$, the theoretical absorption section with the one given by the measurements (see Equations (13) and (14) in [22]). For the H3N2 virus, the experimental data of the microwave absorption spectrum provide $\omega_0 = 2\pi \cdot 8.2$ GHz and an estimated charge $q = 1.16 \cdot 10^7$ $e^-$, hence a threshold of $E_0 = 86.9$ V/m. The result obtained in [22] deserves some further analysis.

The value of the estimated charge $q = 1.16 \cdot 10^7$ $e^-$ was not confirmed in any paper, to the best of our knowledge. The common values of $q$ reported in the literature are of the order of $10^3$ to $10^4$ $e^-$ [58], [59]. For SARS COV-2, the aforementioned ref. [57] indicates $q = 4650$ $e^-$. Applying this value in [22], the electric field threshold is greater than that of the dielectric breakdown in air, approximately equal to 3 MV/m.

This result is confirmed in [54], where an atomic-scale Molecular Dynamics model was developed for the SARS-CoV-2 viral surface to estimate the electric field necessary to rupture the viral membrane via dipole shaking of the virus. The absorption spectrum was found to be essentially flat, i.e., no strong absorption was found in the GHz band. The investigation of the mechanical resiliency of the viral membrane by introducing uniaxial strains in the system showed no pore formation (no puncturing) in the membrane for strains up to 50 %. Such a situation requires $x_{max}/r > 0.5$, where $r$ is the radius of the virion and $x_{max}$ the maximum displacement relative to the center of the virion at the resonance frequency $\omega = \omega_0$. In [54], it results $E_0 = 1.5 \cdot 10^8$ V/m, which is above the dielectric breakdown in air.

These findings further support the hypothesis that dipole shaking is not a viable mechanism for the inactivation of viruses. In fact, the authors of [54] concluded that RF disinfection of enveloped viruses would occur only once sufficient heat was transferred to the virus via a thermal mechanism and not by direct action (shaking) of the RF field oscillations on the viral membrane.

### *C. Patents on the Inactivation of Respiratory Viruses by Non-Thermal Microwave Devices, and related device*

The great social and financial interest in the inactivation of viruses has justified some patent activity, particularly after the outbreak of COVID-19. A search on Espacenet: https://worldwide.espacenet.com/ (3 Sept. 2026) showed 546 results in the worldwide database for the words *virus–inactivation* in the title or in the abstract, with only three results found in the same database for the words microwave–virus–inactivation in the title or abstract. The subset of patents related to the use of human-safe microwaves shows a much smaller number of patents; the interesting ones (according to our judgement) are listed as follows:

(a) U.S. patent No. 6,268,200 *"Biotherapeutic Virus Attenuation Using Variable Frequency Microwave Energy"*, Publication/Grant Date 31 July 2001 and Expiration Date 15 January 2019 (normal expiration after twenty years). IPC Classification A61L 2/00 (Sterilization/disinfection of special particles). The patent is for viral inactivation (attenuation) of lyophilized biotherapeutic products—such as blood-derived proteins or biologics—using variable frequency microwave (VFM) energy, selectively coupling water molecules inside the capsid—a **thermally targeted mechanism**. Assignee: Baxter International, Inc. and Lambda Technologies, Inc.

(b) U.S. patent Application No. 2001/0070624A1, 24 March 2011, *“Microwave resonant Absorption Method and Device for Viruses Inactivation”*. In the Summary we read, *“... a non-thermal method of inactivating the virus through microwave resonant absorption”*. Assignee: National Taiwan University, Taipei City, TW (appl. no. 12/562,591), hosting the research groups of [20–22]. **This patent is not active anymore, as it was abandoned**.

(c) EP4181966A1 “Microwave disinfection system and method” [35], application filed by the Company Elettronica SpA on 24 May 2023, granted on 26 June 2024. From this patent, we quote “*The sanitization rate becomes much higher ... when treatment is carried out in an aerosol. In this regard, the Applicant also carried out a second set of experimental aerosol inactivation tests of a solution containing SARS-CoV-2 using the following test parameters: 8–10 GHz band; 10 MHz steps; 3.2 s dedicated to each individual frequency for a total of 12 min of treatment; incident signal with a **field amplitude of 100 V/m**. ... The above aerosol tests showed an inactivation percentage of SARS-CoV-2 equal to 83%*”.

In this frame we examined the open information about the “virus inactivation device” by the Company e4life, in https://www.e4.life/it/prodotti/e4lifeambient/, (accessed on 4 June 2026). The *e4life* device complies with general European regulations regarding electromagnetic compatibility and electronic device safety, such as Directive 2014/53/EU (RED), but we did not find any certification by a national or international health service/department, such as the ISS (Istituto Superiore di Sanità), concerning its antivirus/disinfection effectiveness.

The fixed version of this device, designed to cover a 25 $m^2$ room (say, a 5 m × 5 m room), is here assumed (in the lack of manufacturer’s information) to emit a field within the 6 V/m limitation at short distances, say 1 m from the device’s horizontally pointing antenna. The field will decay (in the free space approximation) to 1.2 V/m at the opposite wall. Such value is orders of magnitude below those referenced in the aforementioned virus-inactivation literature.

For the Manufacturer E4Life S.r.l. VAT No. 12981490969 (Web site: https://www.e4.life/en/) the Annual Revenue in 2024 is 4,073,807 € (corresponding to about 12,000 sold units, in two types, costing € 500 and € 250). In 2025, the Annual Revenue is 63,694 € (corresponding to about 180 sold units).

## 6. Comments and Conclusions

Although a considerable amount of scientific literature has been devoted to the modeling of the SRET mechanism and its use [20, 60, 61, 62], in our opinion the SRET mechanism was never demonstrated in viruses. In [63], we read: *“Although compact, morphologically well defined, viral nanoparticles have complex inner structures. Heterogeneous elasticity and/or diffuse structures of the several constituents (genome core, lipid layer, etc.) can prevent the development of motional coherence”*, and *“... the hydrated viruses, ... cease to behave as solid nanospheres because they are unable to confine vibrations, unlike the polymer colloid counterparts”*.

Regarding [60], we observe the following. (i) The oversimplified model, leading to Eq. [6] in [60], is not assessed the direct data nor by independent studies; (ii) The experiments are performed with viruses in solutions, hence they do not qualify inactivation means for respiratory viruses in the atmosphere.

To the best of our knowledge, a transformation in viruses (or in other organic media) of a microwave photon into a phonon in the GHz interval has never been directly demonstrated and can hardly happen: microwave energy absorption in these media generates many thermal phonons across a wide frequency spectrum, not a single coherent phonon at a specific frequency. Conversion of a single microwave photon to a single GHz phonon is a frontier of quantum research experimentally conducted in ad-hoc engineered systems (see for instance [64, 65]).

The transformation of microwave photons into phonons (mechanical or lattice vibrations) could occur through the coupling of electromagnetic fields to molecular degrees of freedom. However, this is hard to obtain in organic media due to the high intrinsic mechanical loss and to the thermal inhomogeneity generating local overheating under intense microwave fields, disrupting quantum phase coherence.

The above considerations are not intended to negate the relevance of the analysis of the acoustic response of viruses and bacteria, which encode information about structure and mechanical and biological states; see for instance [66].

The relationship between the percentage inactivation of viruses and the risk reduction (which obviously is not 1:1 nor linear) is analyzed in [67] and in the Airborne Risk Indoor Assessment (ARIA) model, developed and published by the World Health Organization. The ARIA framework provides a rigorous methodology to link reductions in viral loads to corresponding decreases in infection probability [68].

Finally, we read in [69]: *“The most recent development in disinfection systems is in radiation-based systems. This category includes microwave, infrared (IR), and UV-C systems. Microwave-based and IR-based systems typically operate in an indirect manner. Namely, the microwaves (or radio-frequency waves) excite water, which thermally heats and destroys the spike glycoprotein. Thus, microwave radiation can be considered a moist thermal disinfection. Similarly, since IR sources are thermal sources, IR-systems can act as either dry or moist thermal systems”*. No mention is made of any non-thermal-microwave effect on the virions.

Ending considerations follow. Any kind of inactivation of respiratory viruses by e.m. radiation by microwave, depends on three basic parameters: intensity ($W/m^2$), frequency, and exposure time. References [46, 47, 51, 70, 71] pay most attention to frequency and time and seem to neglect intensity. Moreover, the alleged validity of the SRET/CAV model is not confirmed by the inactivation results (see, for example, Figure 4 of [47] for the influenza virus), which appear to be wideband, not confirming the *“photon-to-phonon”* 1:1 transformation and the resonance effects.

Likely, some limited inactivation, due to the microwave irradiation, is related to e.m. intensity peaks (well above the human-safe limits) in the analyzed droplet/aerosol volume.

*Conflict of Interest.* The Authors declare the absence of any conflict of interest and of competing interests.

*Funding.* No external funding applies to this work.